\documentclass{IEEEcsmag}

\usepackage[hidelinks]{hyperref}
\usepackage{multicol}

\expandafter\def\expandafter\UrlBreaks\expandafter{\UrlBreaks\do\/\do\*\do\-\do\~\do\'\do\"\do\-}
\usepackage{upmath,color}
\newcommand{\frameworkname}{\textit{MARF}}
\newcommand{\frameworklongname}{Modular Agentic Review Framework}

\jvol{XX}
\jnum{XX}
\paper{8}
\jmonth{Month}
\jname{Publication Name}
\jtitle{Publication Title}
\pubyear{2021}

\begin{document}

\sptitle{Preprint}

\title{A Modular Agentic Framework for LLM-Based Peer Review}

\author{Davide Piras}
\affil{Department of Mathematics and Computer Science, University of Cagliari, 09121, Italy}

\author{Davide Buscaldi}
\affil{{LIPN}, Sorbonne Paris Nord University, Paris, 93430, France}
\author{Danilo Dess{\'i}}
\affil{Department of Computer Science, College of Computing and Informatics, University of Sharjah, Sharjah, 27272, United Arab Emirates}

\author{Francesco Osborne}
\affil{Knowledge Media Institute, The Open University, Walton Hall, Milton Keynes, MK7 6AA, United Kingdom and 
Department of Business and Law, University of Milano-Bicocca, Milan, Italy}

\author{Diego Reforgiato Recupero}
\affil{Department of Mathematics and Computer Science, University of Cagliari, 09121, Italy}


\begin{abstract}
Peer review is central to scientific quality control but faces growing pressure from increasing submission volumes and limited reviewer availability.
\textcolor{black}{In response, the research community has begun exploring AI-assisted peer-review systems and has established shared benchmarks for their evaluation.}
\textcolor{black}{This paper contributes to this effort by introducing \frameworkname{} (\frameworklongname{}), a novel modular framework for LLM-based automated peer review that integrates scope verification, single-agent score prediction, multi-agent criterion-specific assessment, and score aggregation.}
\textcolor{black}{Its plug-and-play architecture enables controlled comparisons of individual components and their combinations.}
\textcolor{black}{We evaluate \frameworkname{} on four peer-review datasets: ICLR 2017, 2019, 2023, and DeepReview 13K.}
\textcolor{black}{On the ICLR datasets, combining fine-tuned single-agent and multi-agent predictions achieves the highest weighted average Spearman correlation with human reviewer scores (0.509).}
\textcolor{black}{On DeepReview 13K, \frameworkname{} achieves a Spearman correlation of 0.427, outperforming all compared systems, including ScholarPeer, CycleReviewer, and DeepReviewer.}
\end{abstract}

\maketitle

\section{Introduction}

\chapteri{P}eer review is the cornerstone of scientific quality control,  providing the primary mechanism through which research contributions are evaluated for originality, technical soundness, and relevance before publication~\cite{kuznetsov2024can}. However, the rapid growth in the volume of submitted manuscripts has placed increasing strain on this system, lengthening review cycles and making it difficult for conferences and journals to recruit sufficient qualified reviewers~\cite{dinis2024crisis}.
Reviewers are increasingly asked to assess submissions under tight deadlines, which can increase cognitive burden and contribute to variability in evaluation quality. At the same time, programme committees and journal editors face a growing triage problem, since submission pools often include papers that are not sufficiently mature or do not fit the topic of the venue.

These pressures have encouraged researchers and organisations to explore whether generative AI, and in particular Large Language Models (LLMs), can support selected stages of peer review.
The goal of this line of research is typically not to replace human reviewers altogether, but to build systems that can assist them in well-defined tasks: screening out-of-scope or very low-quality submissions for desk rejection, generating supplementary reviews that complement human evaluations and flag potential issues, and summarising key points across multiple reviews to support editorial decisions.

This interest is no longer purely speculative: AI-assisted evaluation is already being piloted in research assessment settings, including human-overseen prescreening of biomedical grant proposals by the ``la Caixa'' Foundation and the AAAI-26 pilot, in which every main-track submission received a clearly identified AI-generated supplementary review while final decisions remained under human control~\cite{carbonellcortes2024ai,biswas2026aaai}.

Recent studies have shown that LLMs can generate scores and feedback that partially approximate the assessments produced by human reviewers~\cite{liang2024can,Thelwall2025}. However, current systems still struggle with aspects of reviewing that require editorial judgement, domain expertise, and technical scrutiny~\cite{liu2023reviewergpt}. To address these limitations, the literature has explored three main directions. First, single-agent approaches use LLMs to perform checklist-based assessment or predict overall review scores~\cite{liu2023reviewergpt,Thelwall2025}. Second, supervised approaches fine-tune models on historical reviews to improve alignment with human judgements~\cite{idahl2025openreviewer}. Third, multi-agent and structured review architectures decompose peer review into specialised roles, stages, or evaluation dimensions, for example by simulating review, rebuttal, and discussion through typed reviewer personas~\cite{jin2024agentreview}, or by using aspect-specific agents and verification modules to assess novelty, technical soundness, and missing comparisons~\cite{goyal2026scholarpeercontextawaremultiagentframework}.

Despite these advances, we still lack modular architectures that integrate these strategies within a single framework. This limits our ability to exploit their complementarity, compare design choices under consistent conditions, and understand the individual and combined contribution of each component to score prediction and feedback generation.

In this paper, we address this gap by proposing \frameworkname{}, a modular framework for automated peer review that integrates these complementary strategies.
\frameworkname{} consists of three components: i)~a scope verification module that flags for editorial screening out-of-scope submissions, ii)~a single-agent submodule that predicts an overall score from the full manuscript and reviewing guidelines, and iii)~a multi-agent submodule in which specialised agents assess predefined criteria (originality, motivation, technical quality, empirical validation, and clarity) before a score aggregation agent synthesises their assessments into a final rating.

\color{black}
The central architectural contribution of \frameworkname{} is the integration of two complementary scoring pathways: direct manuscript assessment and score prediction informed by criterion-specific reviews. The single-agent submodule predicts an overall score directly from the complete manuscript, while the multi-agent submodule uses a dedicated Score Aggregation Agent to assess the manuscript alongside the reviews generated by five specialised agents. Combining these predictions preserves an independent overall judgement while allowing strengths and weaknesses identified through criterion-specific analysis to influence the final rating. Our component-level evaluation examines the contribution of each pathway and demonstrates the benefit of their combination, connecting this architectural design to its empirical assessment.
\color{black}

The architecture follows a plug-and-play design, so that individual components can be replaced or reconfigured without affecting the rest of the pipeline. Since the scoring and aggregation agents can be run either in zero-shot mode or after fine-tuning on human review scores, \frameworkname{} can instantiate and combine the strategies discussed above while also supporting controlled evaluation of individual components and their combinations. 

 The released repository implements this design as configurable software, making it straightforward to replace prompts, models, reviewer agents, or aggregation logic as stronger components become available. 

\color{black}
We evaluate \frameworkname{} on four datasets: ICLR 2017, 2019, 2023, and DeepReview 13K~\cite{zhu-etal-2025-deepreview}, using component-level ablations to assess the contributions of criterion-specific assessment, fine-tuning, and score combination. Across the ICLR datasets, the full MARF configuration achieves the strongest alignment with rankings based on human reviewer scores, measured by a weighted average Spearman correlation of 0.5091. On the more complex DeepReview 13K, it achieves a Spearman correlation of 0.4267, outperforming all compared systems, including CycleReviewer, DeepReviewer, and ScholarPeer.
Combining direct score prediction with criterion-specific multi-agent assessment yields the highest correlation among the evaluated configurations for both tested backbones. Paired bootstrap analysis confirms statistically significant improvements over both fine-tuned components on DeepReview 13K, although the improvement over the fine-tuned Score-Only Agent is not significant on the ICLR datasets.
\color{black}

\color{black}
In summary, this paper makes the following contributions:
\begin{itemize}
    \item We introduce \frameworkname{}, a novel modular framework integrating scope verification, direct single-agent score prediction, criterion-specific multi-agent assessment, and score aggregation.

    \item We conduct component-level ablations on ICLR 2017, 2019, and 2023 to assess how criterion-specific assessment, fine-tuning, and score combination contribute to score prediction.
    
    \item We compare \frameworkname{} with recent automated peer-review systems on DeepReview 13K and examine the benefit of the architecture across two LLM backbones. 

    \item We release the datasets, prompts, and codebase, including configuration files, dataset construction scripts, and examples for replacing agents or aggregation strategies, to support reproducibility, independent architectural comparisons, and framework extension.\footnote{\url{https://github.com/dpiras38/PeerReview}}
\end{itemize}

\color{black}

The remainder of the paper is organised as follows. We first review related work on LLM-based peer review and formalise the automated peer-review task. We then present the architecture of \frameworkname{}, describe the evaluation design, and report the experimental results. Finally, we discuss the limitations of the study and conclude with directions for future work.

\section{Related Work}
\label{sec:relatedwork}

\color{black}LLMs are increasingly being explored as support tools across the scientific workflow, including hypothesis generation, writing assistance, literature synthesis, and research evaluation~\cite{biomedical}. \color{black} More recently, attention has turned to their use in peer review, motivated by the growing difficulty of scaling human reviewing to increasing submission volumes~\cite{liang2024can,kuznetsov2024can}. Early studies suggest that LLMs can generate scores and feedback that partially align with human reviewer assessments~\cite{liang2024can,Thelwall2025} and can assist with structured reviewing tasks such as checklist verification~\cite{liu2023reviewergpt}.
However, early investigations also reveal important limitations in technical scrutiny and overall paper assessment~\cite{liu2023reviewergpt}. 
These findings indicate that off-the-shelf LLMs can support constrained reviewing tasks, but remain insufficient to reproduce the depth and selectivity of expert peer review.

To improve automated reviewing, prior work has explored several complementary strategies. One research direction focuses on prompt engineering and structured reasoning techniques, including role prompting and Chain-of-Thought prompting~\cite{Thelwall2025,liu2023reviewergpt}. Another line of work augments review generation with external evidence, for example through retrieval-based methods that assess novelty and contextual relevance using related literature~\cite{lin2025evaluating}. \color{black}Supervised adaptation has also shown promising results, including fine-tuning on historical review data and reinforcement-learning-based approaches for automated scientific reviewing~\cite{idahl2025openreviewer,REVIEWRL}. \color{black} Other approaches rely on structured review pipelines, such as DeepReview, which combines novelty verification, multi-dimensional assessment, and reliability verification~\cite{zhu-etal-2025-deepreview}. Overall, these studies suggest that prompting, structured reasoning, retrieval, and fine-tuning can substantially improve automated reviewing performance.

More recently, researchers have explored agentic architectures that model peer review as a workflow involving multiple interacting reviewers or specialised modules. CycleReviewer simulates a process in which multiple reviews are generated and then summarised by a senior reviewer~\cite{cyclereviewer}. Generative Agent Reviewers (GAR) introduces reviewer profiles and specialised modules for novelty and paper assessment~\cite{bougie2025generative}, while AgentReview simulates review, rebuttal, and discussion through agents with different behavioural characteristics~\cite{jin2024agentreview}. Scholar Peer adopts a context-aware multi-agent architecture with search-enabled agents for contextualisation and claim verification~\cite{goyal2026scholarpeercontextawaremultiagentframework}. Related efforts, such as \textit{The AI Scientist} and \textit{The AI Scientist-v2}, incorporate automated reviewing into broader agentic scientific-discovery pipelines~\cite{lu2024ai,yamada2025ai}. 

Our work builds on these directions while addressing a different methodological objective. Rather than proposing another fixed reviewing pipeline, we introduce \frameworkname{}, a modular architecture that combines scope verification, single-agent score prediction, criterion-specific multi-agent assessment, and score aggregation within a unified framework. The architecture enables controlled comparison of these strategies under consistent conditions and supports plug-and-play replacement of prompts, models, reviewer agents, and aggregation logic.

\section{Task Definition}
\label{sec:taskdefinition}

We formulate automated peer review as a structured task in which a system receives a manuscript \(P\), its abstract \(A\), a venue description or Call for Papers \(C\), and reviewing guidelines \(G\). The goal is to approximate human reviewing by producing both a quantitative score and, when required, qualitative feedback.

The process has two stages. First, the system performs scope verification:
\[
g(A, C) \rightarrow \{\textit{In-Scope}, \textit{Out-of-Scope}\}.
\]
Submissions classified as \textit{Out-of-Scope} are flagged for editorial screening before full review. Otherwise, the system performs full review:
\[
f(P, G) \rightarrow (\hat{s}, \hat{\mathbf{r}}),
\]
where \(\hat{s} \in [1,10]\) is the predicted score and \(\hat{\mathbf{r}}\) contains criterion-specific textual assessments. In our setting, these criteria are originality, motivation, technical quality, empirical validation, and clarity.

\begin{figure*}
\centering
\includegraphics[width=1\textwidth]{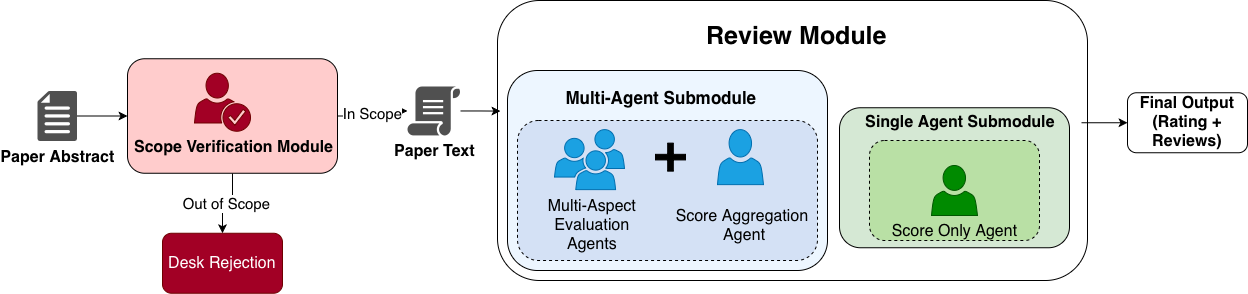}
\caption{Architecture of \frameworkname{}.}
\label{fig:architecture}
\end{figure*}




\section{Architecture} \label{sec:architecture}

\color{black}
This section introduces \frameworkname{}, a new modular multi-agent architecture that integrates venue-scope verification with two complementary approaches to manuscript assessment: direct score prediction and criterion-specific reviewing. Figure~\ref{fig:architecture} illustrates its main components. The Scope Verification Module supports early identification of out-of-scope submissions for editorial screening, avoiding unnecessary full review. The Review Module combines two score predictions: one produced directly from the complete manuscript by a single agent, and another produced by a Score Aggregation Agent. The latter evaluates the manuscript together with the reviews generated by five specialised agents assessing originality, motivation, technical quality, empirical validation, and clarity. As shown in Section~\ref{sec:evaluation}, this combination achieves the highest weighted average correlation among the evaluated configurations. \frameworkname{} produces both an overall rating and textual feedback organised by review criterion. Its modular design allows different single-agent and multi-agent reviewing strategies to be configured and evaluated independently, while supporting the addition or replacement of review criteria.

\color{black}

A key design principle of \frameworkname{} is modularity. Each component is implemented as an independent agent that can be replaced or reconfigured without affecting the overall pipeline. This enables flexible experimentation with different models, prompts, and evaluation strategies. It also allows \frameworkname{} to evolve as more advanced LLMs become available.
\color{black} In the current prototype, all agents in MARF use GPT-4o mini as the underlying language model. Holding the backbone fixed allows us to isolate the effects of agent roles, prompting strategies, and aggregation structures. We also evaluate the score-only, multi-agent, and combined configurations using GPT-5.6 Luna in a zero-shot setting on DeepReview 13K, assessing whether the benefit of combining the two scoring pathways extends to another backbone. \color{black}

Notably, \frameworkname{} does not rely on external retrieval or web access. This was an explicit design choice to isolate the contribution of the evaluation agents without confounding effects from search engines, and to provide a controlled setting for analysing different reviewing strategies within a unified architecture.

\subsection{Scope Verification Module}

The first stage of \frameworkname{} performs scope verification. This module operates on the manuscript abstract and a CfP of the target venue to determine whether the paper falls within scope.

The agent receives as input the CfP together with the manuscript abstract and is prompted to assess their alignment. The output consists of a binary decision (\textit{In Scope} or \textit{Out of Scope}) accompanied by a short justification.

If the paper is classified as \textit{Out of Scope}, it is flagged for editorial screening rather than proceeding automatically to full review. Otherwise, the full manuscript is forwarded to the Review Module. This step reduces unnecessary computation and mirrors real editorial workflows.

\subsection{Review Module}

Submissions that pass the scope verification stage are processed by the \textbf{Review Module}, which combines two complementary evaluation strategies: an overall assessment and a criterion-specific analysis.

\subsubsection{Single-Agent Submodule.}

The Single-Agent Submodule provides an overall evaluation of the manuscript. A single evaluator agent receives the full paper together with the reviewing guidelines and produces an overall score. This component captures the global judgement of the paper, similar to the final recommendation provided by a human reviewer. Its simplicity makes it robust and computationally efficient, while also serving as a strong baseline for comparison. The evaluator agent can also be fine-tuned on relevant peer-review data, using their associated human scores as supervision; our empirical evaluation shows that this fine-tuned configuration improves alignment with human reviewer scores.

\subsubsection{Multi-Agent Submodule.}

The Multi-Agent Submodule decomposes the evaluation process into multiple specialised agents, each responsible for a specific review criterion. In \frameworkname{}, five reviewer agents assess originality, motivation, technical quality, empirical validation, and clarity. Each agent independently analyses the manuscript and generates structured feedback focused on its assigned dimension. This decomposition encourages more focused and interpretable evaluations, reduces the tendency of LLMs to produce generic feedback, and aligns the assessment with standard reviewing practices.
\color{black}
The outputs of the reviewer agents are passed, together with the manuscript, to a \textit{Score Aggregation Agent}. This agent evaluates the manuscript in light of the criterion-specific reviews and produces the Multi-Agent Submodule's overall score.
\color{black}
The Score Aggregation Agent can likewise be fine-tuned on peer-review data, while keeping the criterion-specific reviewer agents fixed.

\subsection{Output}
\color{black}
The final output consists of an overall score and the criterion-specific reviews generated by the specialised reviewer agents. In the current implementation, the final score is obtained by averaging, with equal weights, the predictions of the fine-tuned Single-Agent and Multi-Agent Submodules. Combining these scores complements the single agent's overall assessment with the specialised reviewers' analyses of individual review criteria. This retains a direct judgement of the complete manuscript while allowing strengths and weaknesses identified through criterion-specific examination to influence the final rating. 
\color{black}

\section{Evaluation}
\label{sec:evaluation}
\color{black}
This section presents the experimental evaluation of \frameworkname{}. We pursue four main objectives. First, we evaluate the scope verification module to assess whether it can identify out-of-scope submissions before full review. Second, we conduct a component-level ablation analysis of the review architecture by comparing single-agent and multi-agent configurations, their zero-shot and fine-tuned variants, and their combination in the final \frameworkname{} configuration. This analysis quantifies how criterion-specific multi-agent assessment, fine-tuning, and combining the two review strategies affect alignment with human reviewer scores. Third, we evaluate the same configurations on an editorial triage task, identifying the bottom 10\% of submissions according to human reviewer scores as potential candidates for desk rejection. Finally, we compare \frameworkname{} with recent automated peer-review systems on DeepReview 13K.

\color{black}

\subsection{Experimental Setup}

\subsubsection{Evaluation Design.}

The evaluation follows the four-objective structure introduced above. The first objective is evaluated as a binary classification task, in which the scope verification module determines whether an abstract fits the target venue. The second and third objectives use the ICLR 2017, 2019, and 2023 datasets to compare configurations of \frameworkname{} under consistent conditions, first for score prediction and then for bottom-ranked-paper detection. The fourth objective uses DeepReview 13K to compare the best-performing configurations of \frameworkname{} with recent automated peer-review systems from the literature. Because scope verification operates before full review, we evaluate it separately from the score-prediction experiments.

\subsubsection{Datasets and Splits.}

We use separate datasets for the four evaluation objectives because each objective targets a different capability of \frameworkname{}. Scope verification requires labelled in-scope and out-of-scope abstracts, whereas the other experiments require full papers associated with human reviewer scores.

\begin{itemize}

    \item \textbf{Scope verification dataset}  
    We construct a balanced dataset of 400 abstracts: 200 in-scope abstracts randomly sampled from ICLR 2023 and 200 out-of-scope abstracts collected from computer science venues whose topics are substantially outside the machine-learning focus of ICLR, namely CHI 2023 (Human-Computer Interaction), SOSP 2023 (Operating Systems), and CCS 2022 (Computer Security). The ground truth for this task is a binary \textit{In-Scope}/\textit{Out-of-Scope} label.

    \item \textbf{ICLR 2017}  
    We extract a 250-paper evaluation set from the ICLR 2017 subset of PeerRead~\cite{kang-etal-2018-dataset}, a public peer-review dataset containing 427 submitted papers, official reviews, recommendation scores, confidence scores, and accept/reject decisions. We construct this set by applying stratified sampling based on reviewer ratings, grouping papers into four ranges (1--3, 4--5, 6--7, and 8--10) so that low-, medium-, and high-rated submissions are represented.

\item \textbf{ICLR 2019}  
We extract a balanced evaluation set of 280 papers from the 1,400 papers and associated reviews collected from OpenReview, using the same stratified sampling strategy adopted for ICLR 2017.

\item \textbf{ICLR 2023}  
We extract a balanced evaluation set of 600 papers from the 2,400 papers and associated reviews collected from OpenReview, using the same stratified sampling strategy adopted for ICLR 2017.

   \item \textbf{ICLR fine-tuning dataset}  
   For fine-tuning, we construct a separate training dataset of 600 papers extracted from ICLR submissions available on OpenReview up to and including 2019. \color{black} This training set is disjoint from the ICLR 2017, 2019, and 2023 evaluation sets, ensuring that none of these evaluation papers is used to fine-tune either the Score-Only Agent or the Score Aggregation Agent. \color{black}

\item \textbf{DeepReview 13K (ICLR 2024/25)}  
We use DeepReview 13K~\cite{zhu-etal-2025-deepreview}, a recent benchmark covering ICLR 2024 and 2025 papers. We adopt the predefined test split containing 1,286 papers: 652 from ICLR 2024 and 634 from ICLR 2025.

\end{itemize}

For all score-prediction experiments, the ground-truth score is defined as the average of the ratings assigned by human reviewers. The bottom-10\% detection task also uses this average human score to identify the lowest-rated submissions in each evaluation set.

\color{black}
\subsubsection{Manuscript Preprocessing.}

Before being processed, each manuscript PDF is converted into structured text using GROBID.\footnote{GROBID - \url{https://github.com/grobidOrg/grobid}}
Tables and their captions are retained, allowing the agents to access the quantitative results and experimental comparisons reported in the manuscript. The extracted text also includes mathematical formulas, appendices, and the bibliography. The paper is segmented into sections following its original structure (e.g., Introduction, Related Work, Method, and Experiments) to maintain coherent and readable input for the agents. Figures and images themselves are not extracted, but their numbers, titles, and captions are retained, providing textual context without direct access to the visual content. 
\color{black}

\subsubsection{Evaluated Configurations and Baselines.}

We distinguish between two sets of comparisons: 1) the experiments that compare different single-agent and multi-agent configurations, and 2) the benchmark comparison between \frameworkname{} and external peer-review systems on DeepReview 13K.

For the agent-configuration experiments, we evaluate the following approaches:

\begin{itemize}

\item \textbf{Guideline-Based Reviewer.}  
A single-prompt baseline following Thelwall and Yaghi~\cite{Thelwall2025}, in which the model is prompted with adapted ICLR reviewer guidelines and asked to assign an overall score to the manuscript, accompanied by explanatory feedback.

    \item \textbf{Score-Only Agent.}  
    A single-agent configuration that produces a numerical score without generating intermediate structured reviews.

    \item \textbf{Score-Only Agent with Chain-of-Thought (CoT).}  
    This variant encourages step-by-step reasoning before producing the final score.

    \item \textbf{Multi-Chain CoT (3-Chain Variant).}  
    A sequential prompting strategy in which intermediate outputs are passed across multiple reasoning steps.

    \item \textbf{Multi-Agent Review.}  
    A structured configuration in which multiple specialised agents evaluate different aspects of the paper, followed by a score aggregation step.

    \item \textbf{Score-Only Agent FT.}  
    A fine-tuned version of the Score-Only Agent, trained to predict the rounded average human reviewer score.

    \item \textbf{Multi-Agent Review FT.}  
    A fine-tuned version of the Multi-Agent Review in which only the Score Aggregation Agent is fine-tuned, while the criterion-specific reviewer agents remain fixed.

    \item \textbf{MARF.}  
    The final combined configuration, obtained by averaging the scores produced by the fine-tuned Score-Only Agent and the fine-tuned Multi-Agent Review.
\end{itemize}
\color{black}
All agents in the configurations listed above use GPT-4o mini, specifically the 2024-07-18 model snapshot, with a temperature of 1.0. \color{black} They receive as input the full manuscript, evaluation guidelines aligned with the target venue, and a predefined scoring scale. All prompts used in the experiments are publicly available in our repository\footnote{Repository - \url{https://github.com/dpiras38/PeerReview}}.

\color{black}
For the DeepReview 13K benchmark, we compare the fine-tuned GPT-4o mini configuration of \frameworkname{} with external reviewer models and peer-review systems reported in the literature. We also evaluate three additional configurations of the MARF framework using GPT-5.6 Luna in a zero-shot setting to assess the same review architecture with an additional LLM backbone. The comparison includes:
\color{black}
\begin{itemize}

    \color{black}
    \item \textbf{Score-Only Agent (Luna)}
    A zero-shot implementation of the Score-Only Agent using Luna.

    \item \textbf{Multi-Agent Review (Luna)}
    A zero-shot implementation of the Multi-Agent Review using Luna.

    \item \textbf{MARF (Luna)}
    A zero-shot configuration of the full MARF framework that averages the predictions of the Score-Only Agent (Luna) and Multi-Agent Review (Luna).
\color{black}

    \item \textbf{CycleReviewer-8B FT and CycleReviewer-70B FT}  
    Two fine-tuned CycleReviewer models~\cite{cyclereviewer}, based respectively on Llama-3.1-8B-Instruct and Llama-3.1-70B-Instruct. Both models are trained to simulate the peer-review process by generating reviewer-style feedback, scores, and a meta-review.

    \item \textbf{DeepReviewer-7B FT and DeepReviewer-14B FT}  
    Two fine-tuned DeepReviewer models~\cite{zhu-etal-2025-deepreview}. DeepReviewer-7B is based on Qwen2.5-7B-Instruct, while DeepReviewer-14B is based on Phi-4 14B. They are trained within the DeepReview framework, which uses multi-stage reasoning for novelty verification, multi-dimensional assessment, and reliability verification.

    \item \textbf{ScholarPeer}  
    A context-aware multi-agent framework~\cite{goyal2026scholarpeercontextawaremultiagentframework} that uses Gemini 3 Pro as the core model for all agents. It combines search-enabled agents for domain contextualisation, missing-baseline detection, and claim verification against external literature.

\end{itemize}

\subsubsection{Fine-Tuning Setup.}
\color{black}
We fine-tuned two agents: the Score-Only Agent and the Score Aggregation Agent, which integrates the outputs of the five criterion-specific reviewers. Their numerical outputs provide straightforward supervision targets, allowing both agents to be trained using historical human reviewer scores. Both were fine-tuned on 600 papers from the ICLR training set, using the previously specified GPT-4o mini snapshot. Fine-tuning LLMs using full manuscripts as inputs can require substantial computational resources. In this study, the OpenAI fine-tuning API simplified the process by handling the training infrastructure.

Training examples were stored in JSONL format. Each input contained the full manuscript text and the corresponding reviewing prompt. For the Score Aggregation Agent, the input also included the five criterion-specific reviews. In both configurations, the target score was the mean of the human reviewer ratings for the paper, rounded to the nearest integer. Each agent was trained to return only the numerical score, without accompanying reviews. Training was performed for three epochs, with a batch size of 1 and a learning rate multiplier of 1.8.

\color{black}

\subsubsection{Evaluation Metrics.}

We use different metrics for the four objectives. Scope verification is evaluated using accuracy, precision, recall, and F1-score.

\color{black}
Score prediction is evaluated using Spearman rank correlation, which measures the association between the rankings induced by model predictions and mean human reviewer scores. The coefficient ranges from $-1$ to $1$, with zero indicating no rank correlation. As a general interpretative guide, positive correlations can be described as weak at 0.10--0.39, moderate at 0.40--0.69, and strong or very strong from 0.70 upwards. 
For context, representative studies in automated peer review report their strongest correlations at around 0.4--0.5, with results varying across datasets and benchmarks~\cite{Thelwall2025,goyal2026scholarpeercontextawaremultiagentframework}.
\color{black}
For each paper, the predicted score is computed as the average of five independent inference runs to reduce stochastic variability.

\color{black}
We evaluate editorial triage support by identifying the bottom 10\% of submissions as potential candidates for desk rejection. Specifically, we measure the proportion of papers in the lowest-rated 10\% according to average human reviewer scores that also appear in the lowest-rated 10\% predicted by each method. This overlap requires careful interpretation because human reviewers themselves can disagree substantially over which papers to select. For example, the NeurIPS 2021 consistency experiment found that, on average, 50.6\% of papers accepted by one committee were rejected by the other~\cite{beygelzimer2023consistency}. Notably, selecting 10\% of submissions uniformly at random yields an expected overlap of 10\%, providing an analytical chance baseline against which to interpret the reported results. 

\color{black}

For the DeepReview 13K benchmark comparison, we report Spearman correlation and compare \frameworkname{} with the results reported for recent systems on the same dataset.

\subsection{Results}
\color{black}
In this section, we report the results of four experiments covering 1) scope verification, 2) score prediction and component ablation, 3) editorial triage, and 4) comparison on the DeepReview 13K benchmark. Finally, we assess the statistical significance of score-prediction differences using paired bootstrap analysis.
\color{black}

\subsubsection{Scope Verification.}

The scope verification module of \frameworkname{} achieves strong performance on the balanced abstract dataset, with 98.25\% accuracy, 97.50\% recall, 98.98\% precision, and an F1-score of 98.23\%. This result indicates that the module can reliably filter out submissions that fall outside the venue scope before the full review stage.

\subsubsection{Score Prediction.}

\begin{table*}[ht]
\centering
\caption{Spearman rank correlation between automated and human reviewer scores across ICLR datasets. The weighted average is computed using dataset sizes.}
\label{tab:spearman_results}
\begin{tabular}{lcccc}
\hline
\textbf{Method} & \textbf{ICLR 2023} & \textbf{ICLR 2019} & \textbf{ICLR 2017} & \textbf{Weighted Avg.} \\
\hline
Guideline-Based Reviewer & 0.2617 & 0.2971 & 0.4059 & 0.3024 \\
Score-Only Agent & 0.3001 & 0.2723 & 0.3429 & 0.3026 \\
Score-Only Agent with CoT & 0.3646 & 0.3036 & 0.3511 & 0.3464 \\
Multi-Chain CoT & 0.3186 & 0.2851 & 0.2831 & 0.3024 \\
Multi-Agent Review & 0.3455 & 0.4005 & 0.3907 & 0.3692 \\
\hline
Score-Only Agent FT & 0.4774 & \textbf{0.5164} & 0.5350 & 0.4999 \\
Multi-Agent Review FT & 0.4059 & 0.4165 & 0.4748 & 0.4238 \\
\hline
MARF & \textbf{0.4937} & 0.5149 & \textbf{0.5396} & \textbf{0.5091} \\
\hline
\end{tabular}
\end{table*}

\color{black}
Table~\ref{tab:spearman_results} compares \frameworkname{} with the Guideline-Based Reviewer baseline, adapted from Thelwall and Yaghi~\cite{Thelwall2025}, and provides a component-level ablation analysis. This analysis clarifies the relative contributions and effectiveness of single-agent and multi-agent approaches to score prediction. In the zero-shot setting, the Multi-Agent Review achieves a weighted average correlation of 0.3692, exceeding both the Score-Only Agent (0.3026) and the Guideline-Based Reviewer (0.3024). 
The improvement over the Score-Only Agent highlights the value of using multiple agents specialised in different review criteria.
Fine-tuning improves both configurations: the Score-Only Agent increases from 0.3026 to 0.4999, while the Multi-Agent Review increases from 0.3692 to 0.4238. Finally, combining the two fine-tuned components in \frameworkname{} yields the highest weighted average correlation (0.5091), compared with 0.4999 for the Score-Only Agent FT and 0.4238 for the Multi-Agent Review FT. \frameworkname{} also achieves the best result on ICLR 2023 and ICLR 2017, while the Score-Only Agent FT performs best on ICLR 2019. These comparisons indicate that, while supervised adaptation produces the largest numerical gains, criterion-specific multi-agent assessment provides a valuable scoring signal that yields the strongest overall performance when combined with direct score prediction. Prompting-only approaches, including the Chain-of-Thought variants, remain substantially weaker than the fine-tuned and combined configurations. This finding has practical relevance because prompting-based LLM reviewing tools have already been trialled with researchers on their own manuscripts~\cite{liang2024can}, and AI-generated reviews have been incorporated into live conference peer-review pilots~\cite{biswas2026aaai}.
\color{black}

\begin{table*}[ht]
\centering
\caption{\color{black}Overlap between human and automated bottom-10\% paper selections, expressed as the percentage of human-selected papers also identified by each method.\color{black}}
\label{tab:bottom_accuracy}
\begin{tabular}{lcccc}
\hline
\textbf{Method} & \textbf{ICLR 2023} & \textbf{ICLR 2019} & \textbf{ICLR 2017 } & \textbf{Weighted Avg.} \\
\hline
\textcolor{black}{Chance Baseline
} & \textcolor{black}{10.00\%} & \textcolor{black}{10.00\%} & \textcolor{black}{10.00\%} & \textcolor{black}{10.00\%} \\
Guideline-Based Reviewer & 35.00\% & 25.00\% & 36.00\% & 32.72\% \\
Score-Only Agent & 25.00\% & 25.00\% & 28.00\% & 25.66\% \\
Score-Only Agent with CoT & 35.00\% & 32.14\% & 16.00\% & 30.09\% \\
Multi-Chain CoT & 30.00\% & 17.85\% & 28.00\% & 26.52\% \\
Multi-Agent Review & 38.33\% & 28.57\% & 32.00\% & 34.50\% \\
\hline
Score-Only Agent FT & 40.00\% & 39.28\% & 28.00\% & 37.17\% \\
Multi-Agent Review FT & 48.33\% & 39.28\% & 32.00\% & 42.47\% \\
\hline
MARF & \textbf{54.16\%} & \textbf{46.42\%} & \textbf{52.00\%} & \textbf{51.75\%} \\
\hline
\end{tabular}
\end{table*}

\subsubsection{Bottom 10\% Paper Detection.}

Table~\ref{tab:bottom_accuracy} reports the overlap between the bottom 10\% of papers according to human scores and the bottom 10\% predicted by each method.
MARF achieves the best performance across all datasets, with the highest weighted average accuracy (51.75\%) and the best result on ICLR 2023 (54.16\%), ICLR 2019 (46.42\%), and ICLR 2017 (52.00\%). This indicates that combining the two submodules is particularly effective not only for score prediction, but also for the practical task of identifying weak submissions. \textcolor{black}{Notably, MARF's weighted average overlap of 51.75\% is approximately 5.2 times the 10\% chance baseline, demonstrating substantial alignment with the human-defined selection.}

The strongest individual configuration is the Multi-Agent Review FT (42.47\%), followed by the Score-Only Agent FT (37.17\%). Interestingly, this differs from the score-prediction results, where the fine-tuned single-agent configuration was the strongest standalone method. This suggests that detecting low-quality papers may benefit especially from criterion-specific assessment, since weaknesses in originality, technical quality, empirical validation, or clarity can provide useful signals for identifying submissions that are likely to fall at the bottom of the ranking.

Fine-tuning again improves performance substantially. The Multi-Agent Review increases from 34.50\% to 42.47\%, while the Score-Only Agent increases from 25.66\% to 37.17\%. Among the non-fine-tuned configurations, the Multi-Agent Review performs best (34.50\%), further supporting the idea that decomposing the evaluation into specialised dimensions is useful for triage-oriented tasks. By contrast, prompting-only strategies remain comparatively weaker: Chain-of-Thought improves over the basic Score-Only Agent (30.09\% vs. 25.66\%), but does not approach the fine-tuned or combined configurations.

Overall, these results reinforce the main design rationale of MARF. Editorial triage requires both accurate scoring and sensitivity to specific weaknesses that make a submission problematic. The combined configuration captures both signals, leading to the most robust identification of low-rated papers across all three ICLR datasets.

\subsubsection{DeepReview 13K Benchmark Comparison.}

\begin{table}[ht]
\caption{Spearman correlation results on the DeepReview 13K dataset.}
\label{tab:deepreview_results}
\begin{tabular}{lc}
\hline
\textbf{Method} & \textbf{DeepReview 13K} \\
\hline
CycleReviewer-8B FT & 0.2700 \\
CycleReviewer-70B FT & 0.2700 \\
DeepReviewer-7B FT & 0.3100 \\
\color{black}Multi-Agent Review (Luna) & \color{black}0.3187 \\
\color{black}Score-Only Agent (Luna) & \color{black}0.3433 \\
\color{black}MARF (Luna) & \color{black}0.3470 \\
DeepReviewer-14B FT & 0.3600 \\
Multi-Agent Review FT (GPT-4o mini)  & 0.3877 \\
Score-Only Agent FT (GPT-4o mini) & 0.3972 \\
ScholarPeer & 0.4200 \\
\textbf{MARF FT (GPT-4o mini)} & \textbf{0.4267} \\
\hline
\end{tabular}
\end{table}

Table~\ref{tab:deepreview_results} reports the Spearman correlation results on the DeepReview 13K benchmark. \textcolor{black}{MARF achieves the highest Spearman correlation among the compared systems (0.4267), narrowly exceeding ScholarPeer (0.4200). This result is notable because Scholar Peer, developed by Google, combines Gemini 3 Pro with Google Search-enabled agents that retrieve and verify information from external literature~\cite{goyal2026scholarpeercontextawaremultiagentframework}. These capabilities provide additional contextual evidence for assessing novelty and technical claims, giving Scholar Peer an information advantage over MARF, which does not use external retrieval or web access.} This suggests that the combination of score-focused and review-generating submodules can produce a highly competitive evaluation signal even in a controlled setting based only on the manuscript, guidelines, and model-based agents.

The individual fine-tuned components of MARF also perform strongly: the Score-Only Agent FT reaches 0.3972, and the Multi-Agent Review FT reaches 0.3877. Both outperform CycleReviewer-8B and CycleReviewer-70B (0.2700), as well as DeepReviewer-7B (0.3100) and DeepReviewer-14B (0.3600). This shows that the final result is not driven only by score averaging, since both fine-tuned components already provide competitive evaluation signals.

\color{black}
The MARF configuration using GPT-5.6 Luna also achieves highly competitive performance in a zero-shot setting, outperforming several fine-tuned alternatives. The full zero-shot MARF configuration reaches a Spearman correlation of 0.3470, exceeding CycleReviewer-8B FT and CycleReviewer-70B FT (both 0.2700), as well as DeepReviewer-7B FT (0.3100). It also approaches DeepReviewer-14B FT (0.3600), despite operating without task-specific fine-tuning. Among the Luna configurations, MARF achieves the highest correlation, exceeding both the Score-Only Agent (0.3433) and Multi-Agent Review (0.3187). These results support the value of combining direct score prediction with criterion-specific assessment across different backbones and show that MARF can compete with specialised fine-tuned reviewers without task-specific training.
\color{black}

\color{black}
\subsubsection{Statistical Significance Analysis.}

To assess whether differences in Spearman correlation between MARF and the individual configurations are statistically significant, we use a paired non-parametric bootstrap procedure at the paper level. For each evaluation set containing $N$ papers, we generate 10,000 bootstrap samples of size $N$ by sampling with replacement. Within each bootstrap sample, we recompute each method's Spearman correlation with mean human reviewer scores and calculate the difference, $\Delta\rho_s$, between MARF and the comparison method. Using the same sampled papers for both methods preserves the paired nature of the predictions. We construct a 95\% percentile confidence interval from the bootstrap distribution of these differences and consider a difference statistically significant at the 0.05 level when this interval excludes zero.

For the ICLR datasets, we conduct separate analyses for each year and an additional pooled analysis combining papers from ICLR 2017, 2019, and 2023 to provide an overall comparison. In both the individual and pooled analyses, MARF significantly outperforms all individual configurations except Score-Only Agent FT. Although MARF achieves a higher weighted average correlation than Score-Only Agent FT (0.5091 vs. 0.4999), this difference is not statistically significant in either the individual or pooled comparisons.

On the larger DeepReview 13K benchmark, we apply the same procedure to compare the fine-tuned GPT-4o mini configuration of MARF with its two constituent components, Score-Only Agent FT and Multi-Agent Review FT. MARF achieves a statistically significant improvement over both components, further supporting the benefit of combining the two assessment strategies on this benchmark.

\color{black}

\section{Limitations}
\label{sec:limitations}

Although \frameworkname{} achieves strong empirical results, we also need to reflect on a few limitations that future work should address.

First, our evaluation is restricted to computer science papers and, more specifically, to ICLR review data. The reported findings therefore reflect the reviewing culture, scoring conventions, and evaluation criteria of a specific research community. Other disciplines, such as medicine, law, or the social sciences, may place different emphasis on methodological rigour, novelty, ethical considerations, interpretability, or practical relevance. The generalisability of \frameworkname{} beyond ICLR-style reviewing therefore remains to be assessed.

\color{black}
Second, our evaluation uses correlation with human reviewer scores as its main metric, following established practice in automated peer-review research~\cite{Thelwall2025,goyal2026scholarpeercontextawaremultiagentframework}. This enables direct comparison with several previous systems evaluated using the same measure on DeepReview 13K. However, other important dimensions of AI-generated review quality remain to be explored. Future work should therefore complement the benchmark evaluation with a dedicated human assessment of the generated feedback, examining its factual correctness and specificity alongside its usefulness and actionability for authors, reviewers, and editors.
\color{black}

Third, \frameworkname{} is trained and evaluated using historical human reviewer scores. These scores provide a practical supervision and evaluation signal, but they do not constitute an objective ground truth. Peer review is inherently subjective, and reviewer ratings may vary substantially even for the same paper. As a result, improved agreement with historical scores should be interpreted as alignment with observed reviewing behaviour rather than as a direct measure of scientific quality. Moreover, fine-tuning on past review data may reinforce biases or inconsistencies present in those data, while the system may still inherit known limitations of LLMs, including sensitivity to prompting, occasional generic feedback, and variability across repeated runs.

\color{black}
Fourth, the outputs of \frameworkname{}, like those of other current AI systems for peer review, require independent human scrutiny and should not serve as the sole basis for editorial decisions. The current evaluation does not establish sufficient reliability for autonomous editorial decision-making, and excessive reliance on automated assessments may introduce automation bias. \frameworkname{} is therefore intended to assist rather than replace human judgement, with final editorial decisions remaining under human responsibility. Further research is needed to improve transparency and interpretability, mitigate biases inherited from historical review data, and develop appropriate safeguards for responsible deployment.
\color{black}

Finally, \frameworkname{} intentionally does not rely on external retrieval or web access. This design choice allows us to isolate the contribution of the reviewing agents in a controlled setting, but it also limits the types of assessment the system can perform. In particular, tasks such as verifying novelty against the latest literature, checking factual claims against external sources, or situating a manuscript within a rapidly evolving research landscape are outside the current scope of the system.

Future work should therefore investigate broader disciplinary coverage, dedicated human evaluation of generated reviews, stronger robustness analyses, the integration of external evidence when appropriate, and safeguards against bias propagation in automated reviewing.

\section{Conclusions}
\label{sec:conclusions}

In this work, we presented \frameworkname{}, a modular framework for automated peer review that integrates scope verification, score prediction, criterion-specific feedback generation, and score aggregation within a single configurable architecture. The central idea of the framework is to combine complementary reviewing strategies: a score-focused approach that estimates the overall quality of the manuscript and a structured review-generating approach that assesses the paper across multiple dimensions while also contributing an additional scoring signal.

The empirical evaluation shows that this combination is effective across multiple peer-review settings. On the ICLR 2017, 2019, and 2023 datasets, \frameworkname{} obtains the best weighted average Spearman correlation with human reviewer scores (0.5091) and the best weighted average accuracy in identifying the bottom 10\% lowest-rated papers (51.75\%). On DeepReview 13K, \frameworkname{} also achieves the highest correlation among the compared systems (0.4267). These results reinforce the main design rationale of the framework: combining score-focused assessment with structured feedback generation produces a more robust scoring signal than relying on either strategy independently.

The results also clarify the role of the different strategies explored in the paper. Fine-tuning substantially improves alignment with human scores, while criterion-specific multi-agent assessment is the strongest non-fine-tuned strategy and is particularly useful for triage-oriented tasks. At the same time, approaches based only on direct prompting or Chain-of-Thought remain clearly weaker than the fine-tuned and combined configurations. Taken together, these findings support combining direct score prediction with criterion-specific assessment to improve alignment with human reviewer scores, while the practical usefulness of the generated feedback remains to be established through dedicated human evaluation.

\color{black}
Future work will build on these results in five directions. \color{black} First, we will extend the evaluation beyond computer science and ICLR-style reviewing to assess how well \frameworkname{} generalises across disciplines, venues, and reviewing cultures. \textcolor{black}{Second, we plan to conduct a dedicated human evaluation of the generated reviews, with particular emphasis on their usefulness and actionability for authors, reviewers, and editors, alongside factual correctness and specificity.} Third, we will investigate the integration of external evidence, including retrieval-based methods, to support novelty assessment, factual verification, and contextualisation within rapidly evolving research areas. \textcolor{black}{Fourth, we will conduct criterion-level ablations, removing one specialised reviewer agent at a time to assess the contribution of each review criterion to the performance of the multi-agent submodule.} Finally, we will extend the current implementation into a more complete research tool, making it easier to configure experiments, replace models and prompts, add reviewer agents or criteria, and benchmark alternative automated peer-review systems.

\def\refname{REFERENCES}
\bibliographystyle{IEEEtran}
\bibliography{ref}

@inproceedings{REVIEWRL,
    title = "{R}eview{RL}: Towards Automated Scientific Review with {RL}",
    author = "Zeng, Sihang  and
      Tian, Kai  and
      Zhang, Kaiyan  and
      Wang, Yuru  and
      Gao, Junqi  and
      Liu, Runze  and
      Yang, Sa  and
      Li, Jingxuan  and
      Long, Xinwei  and
      Ma, Jiaheng  and
      Qi, Biqing  and
      Zhou, Bowen",
    editor = "Christodoulopoulos, Christos  and
      Chakraborty, Tanmoy  and
      Rose, Carolyn  and
      Peng, Violet",
    booktitle = "Proceedings of the 2025 Conference on Empirical Methods in Natural Language Processing",
    month = nov,
    year = "2025",
    address = "Suzhou, China",
    publisher = "Association for Computational Linguistics",
    url = "https://aclanthology.org/2025.emnlp-main.857/",
    doi = "10.18653/v1/2025.emnlp-main.857",
    pages = "16931--16943",
    ISBN = "979-8-89176-332-6"
}

@inproceedings{biomedical,
  title     = {Large Language Models as Biomedical Hypothesis Generators: A Comprehensive Evaluation},
  author    = {Qi, Biqing and Zhang, Kaiyan and Tian, Kai and Li, Haoxiang and Chen, Zhang-Ren and Zeng, Sihang and Hua, Ermo and Jinfang, Hu and Zhou, Bowen},
  booktitle = {Proceedings of the First Conference on Language Modeling (COLM 2024)},
  year      = {2024}
}

@article{dinis2024crisis,
  title={The crisis of peer review: Part of the evolution of science},
  author={Horta, Hugo and Jung, Jisun},
  journal={Higher Education Quarterly},
  volume={78},
  number={4},
  pages={e12511},
  year={2024},
  doi={10.1111/hequ.12511},
  publisher={Wiley}
}

@inproceedings{lin2025evaluating,
  title={Evaluating and enhancing large language models for novelty assessment in scholarly publications},
  author={Lin, Ethan and Peng, Zhiyuan and Fang, Yi},
  booktitle={Proceedings of the 1st Workshop on AI and Scientific Discovery: Directions and Opportunities},
  pages={46--57},
  year={2025}
}

@inproceedings{bougie2025generative,
  title={Generative reviewer agents: Scalable simulacra of peer review},
  author={Bougie, Nicolas and Watanabe, Narimawa},
  booktitle={Proceedings of the 2025 Conference on Empirical Methods in Natural Language Processing: Industry Track},
  pages={98--116},
  year={2025}
}

@article{liang2024can,
  title={Can large language models provide useful feedback on research papers? A large-scale empirical analysis},
  author={Liang, Weixin and Zhang, Yuhui and Cao, Hancheng and Wang, Binglu and Ding, Daisy Yi and Yang, Xinyu and Vodrahalli, Kailas and He, Siyu and Smith, Daniel Scott and Yin, Yian and others},
  journal={NEJM AI},
  volume={1},
  number={8},
  pages={AIoa2400196},
  year={2024},
  publisher={Massachusetts Medical Society}
}

@article{lu2024ai,
  title={The AI Scientist: Towards Fully Automated Open-Ended Scientific Discovery},
  author={Lu, Chris and Lu, Cong and Tjarko Lange, Robert and Foerster, Jakob and Clune, Jeff and Ha, David},
  journal={arXiv e-prints},
  pages={arXiv--2408},
  year={2024}
}

@article{liu2023reviewergpt,
  title={Reviewergpt? an exploratory study on using large language models for paper reviewing},
  author={Liu, Ryan and Shah, Nihar B},
  journal={arXiv preprint arXiv:2306.00622},
  year={2023}
}

@article{kuznetsov2024can,
  title={What can natural language processing do for peer review?},
  author={Kuznetsov, Ilia and Afzal, Osama Mohammed and Dercksen, Koen and Dycke, Nils and Goldberg, Alexander and Hope, Tom and Hovy, Dirk and Kummerfeld, Jonathan K and Lauscher, Anne and Leyton-Brown, Kevin and others},
  journal={arXiv preprint arXiv:2405.06563},
  year={2024}
}

@inproceedings{idahl2025openreviewer,
  title={Openreviewer: A specialized large language model for generating critical scientific paper reviews},
  author={Idahl, Maximilian and Ahmadi, Zahra},
  booktitle={Proceedings of the 2025 Conference of the Nations of the Americas Chapter of the Association for Computational Linguistics: Human Language Technologies (System Demonstrations)},
  pages={550--562},
  year={2025}
}

@inproceedings{jin2024agentreview,
  title={Agentreview: Exploring peer review dynamics with llm agents},
  author={Jin, Yiqiao and Zhao, Qinlin and Wang, Yiyang and Chen, Hao and Zhu, Kaijie and Xiao, Yijia and Wang, Jindong},
  booktitle={Proceedings of the 2024 Conference on Empirical Methods in Natural Language Processing},
  pages={1208--1226},
  year={2024}
}

@article{yamada2025ai,
  title={The ai scientist-v2: Workshop-level automated scientific discovery via agentic tree search},
  author={Yamada, Yutaro and Lange, Robert Tjarko and Lu, Cong and Hu, Shengran and Lu, Chris and Foerster, Jakob and Clune, Jeff and Ha, David},
  journal={arXiv preprint arXiv:2504.08066},
  year={2025}
}

@inproceedings{kang-etal-2018-dataset, title = "A Dataset of Peer Reviews ({P}eer{R}ead): Collection, Insights and {NLP} Applications", author = "Kang, Dongyeop and Ammar, Waleed and Dalvi, Bhavana and van Zuylen, Madeleine and Kohlmeier, Sebastian and Hovy, Eduard and Schwartz, Roy", editor = "Walker, Marilyn and Ji, Heng and Stent, Amanda", booktitle = "Proceedings of the 2018 Conference of the North {A}merican Chapter of the Association for Computational Linguistics: Human Language Technologies, Volume 1 (Long Papers)", month = jun, year = "2018", address = "New Orleans, Louisiana", publisher = "Association for Computational Linguistics", url = "https://aclanthology.org/N18-1149/", doi = "10.18653/v1/N18-1149", pages = "1647--1661" }

@article{Thelwall2025,
  author  = {Thelwall, Mike and Yaghi, Ahmad},
  title   = {Evaluating the predictive capacity of ChatGPT for academic peer review outcomes across multiple platforms},
  journal = {Scientometrics},
  volume  = {130},
  pages   = {5285--5307},
  year    = {2025},
  doi     = {10.1007/s11192-025-05287-1}
}

@misc{goyal2026scholarpeercontextawaremultiagentframework,
      title={ScholarPeer: A Context-Aware Multi-Agent Framework for Automated Peer Review}, 
      author={Palash Goyal and Mihir Parmar and Yiwen Song and Hamid Palangi and Tomas Pfister and Jinsung Yoon},
      year={2026},
      eprint={2601.22638},
      archivePrefix={arXiv},
      primaryClass={cs.MA},
      url={https://arxiv.org/abs/2601.22638}, 
}

@inproceedings{zhu-etal-2025-deepreview,
    title = "{D}eep{R}eview: Improving {LLM}-based Paper Review with Human-like Deep Thinking Process",
    author = "Zhu, Minjun  and
      Weng, Yixuan  and
      Yang, Linyi  and
      Zhang, Yue",
    editor = "Che, Wanxiang  and
      Nabende, Joyce  and
      Shutova, Ekaterina  and
      Pilehvar, Mohammad Taher",
    booktitle = "Proceedings of the 63rd Annual Meeting of the Association for Computational Linguistics (Volume 1: Long Papers)",
    month = jul,
    year = "2025",
    address = "Vienna, Austria",
    publisher = "Association for Computational Linguistics",
    url = "https://aclanthology.org/2025.acl-long.1420/",
    doi = "10.18653/v1/2025.acl-long.1420",
    pages = "29330--29355",
    ISBN = "979-8-89176-251-0"
}

@inproceedings{cyclereviewer,
 author = {Weng, Yixuan and Zhu, Minjun and Bao, Guangsheng and Zhang, Hongbo and Wang, Jindong and Zhang, Yue and Yang, Linyi},
 booktitle = {International Conference on Learning Representations},
 editor = {Y. Yue and A. Garg and N. Peng and F. Sha and R. Yu},
 pages = {3669--3709},
 title = {CycleResearcher: Improving Automated Research via Automated Review},
 url = {https://proceedings.iclr.cc/paper_files/paper/2025/file/0a48036026dc7946ef6033ae14719cc5-Paper-Conference.pdf},
 volume = {2025},
 year = {2025}
}

@article{carbonellcortes2024ai,
  title = {AI-assisted prescreening of biomedical research proposals: ethical considerations and the pilot case of {``la Caixa''} Foundation},
  author = {Carbonell Cort{\'e}s, Carla and Parra-Rojas, C{\'e}sar and P{\'e}rez-Lozano, Albert and Arcara, Francesca and Vargas-S{\'a}nchez, Sarasuadi and Fern{\'a}ndez-Montenegro, Raquel and Casado-Mar{\'i}n, David and Rondelli, Bernardo and L{\'o}pez-Verdeguer, Ignasi},
  journal = {Data \& Policy},
  volume = {6},
  pages = {e49},
  year = {2024},
  doi = {10.1017/dap.2024.41},
  publisher = {Cambridge University Press}
}

@misc{biswas2026aaai,
  title = {AI-Assisted Peer Review at Scale: The {AAAI-26} AI Review Pilot},
  author = {Biswas, Joydeep and Schoepp, Sheila and Vasan, Gautham and Opipari, Anthony and Zhang, Arthur and Hu, Zichao and Joseph, Sebastian and Lease, Matthew and Li, Junyi Jessy and Stone, Peter and Wagstaff, Kiri L. and Taylor, Matthew E. and Jenkins, Odest Chadwicke},
  year = {2026},
  eprint = {2604.13940},
  archivePrefix = {arXiv},
  primaryClass = {cs.AI},
  url = {https://arxiv.org/abs/2604.13940}
}

@misc{beygelzimer2023consistency,
  author = {Beygelzimer, Alina and Dauphin, Yann N. and Liang, Percy and Vaughan, Jennifer Wortman},
  title = {Has the Machine Learning Review Process Become More Arbitrary as the Field Has Grown? The {NeurIPS} 2021 Consistency Experiment},
  year = {2023},
  eprint = {2306.03262},
  archivePrefix = {arXiv},
  primaryClass = {cs.LG},
  doi = {10.48550/arXiv.2306.03262},
  url = {https://arxiv.org/abs/2306.03262}
}

\begin{IEEEbiography}{Davide Piras}{\,} is a National PhD student at the University of Cagliari, Italy, working on artificial intelligence and natural language processing. Contact him at d.piras38@studenti.unica.it.
\end{IEEEbiography}

\begin{IEEEbiography}{Davide Buscaldi}{\,} is Associate Professor at LIPN, Sorbonne Paris North University and Assistant Professor at Ecole Polytechnique in Paris, France. Contact him at davide.buscaldi@lipn.univ-paris13.fr.
\end{IEEEbiography}

\begin{IEEEbiography}{Francesco Osborne}{\,} is a Senior Research Fellow at the Knowledge Media Institute, The Open University, UK, and an Associate Professor at the University of Milano-Bicocca, Italy. Contact him at francesco.osborne@open.ac.uk.
\end{IEEEbiography}

\begin{IEEEbiography}{Danilo Dess\'{i}} is an Assistant Professor in the Department of Computer Science at the University of Sharjah, UAE. Contact him at ddessi@sharjah.ac.ae.
\end{IEEEbiography}

\begin{IEEEbiography}{Diego Reforgiato Recupero}{\,} is a Full Professor at the Department of Mathematics and Computer Science, University of Cagliari, Italy. Contact him at diego.reforgiato@unica.it.
\end{IEEEbiography}

\end{document}